\documentclass[a4paper,onecolumn,11pt,unpublished]{quantumarticle}
\pdfoutput=1
\usepackage[utf8]{inputenc}
\usepackage[english]{babel}
\usepackage[T1]{fontenc}
\usepackage{amsmath}
\usepackage{amssymb}
\usepackage{mathtools}
\usepackage{amsfonts}
\usepackage{hyperref}
\usepackage{amsthm}
\usepackage{comment}
\usepackage{subcaption}
\usepackage{graphicx}

\newcommand{\tr}{\mathrm{tr}}
\newcommand{\ket}[1]{| #1 \rangle}
\newcommand{\bra}[1]{\langle #1|}

\newcommand{\bracket}[3]{\langle #1|#2|#3 \rangle}

\newcommand{\ketbra}[1]{\ket{#1}\!\bra{#1}}

\newcommand{\id}{\mathbb{I}}
\newcommand{\mc}{\mathcal}

\newcommand{\op}[2]{|#1\rangle\langle #2|}
\newtheorem{thm}{Theorem}[section]
\newtheorem{cor}[thm]{Corollary}

\newtheorem{prop}[thm]{Proposition}

\newcommand{\bea}{\begin{eqnarray}}
\newcommand{\eea}{\end{eqnarray}}

\newcommand{\ps}{P_{\mathrm{succ}}}

\usepackage{mathtools, color}

\definecolor{cool_green}{rgb}{0.0, 0.5, 0.0}

\usepackage{tikz}
\usepackage{lipsum}
\usetikzlibrary{calc}
\usetikzlibrary{arrows.meta}

\usepackage[numbers]{natbib}
\begin{document}

\title{Measurement Hierarchies in Maximum-Confidence Discrimination of Symmetric Quantum States}
\author{Anna Honeycutt}
\affiliation{Department of Physics, University of Illinois Urbana-Champaign, Urbana, IL, USA}

\email{annagh2@illinois.edu}
\thanks{Corresponding author.}

\author{Hanwool Lee}
\affiliation{Faculty of Information Technology, University of Jyväskylä, Finland}

\email{hanwool.h.lee@jyu.fi}
\thanks{Corresponding author.}

\author{Eric Chitambar}
\affiliation{Department of Electrical and Computer Engineering, Coordinated Science Laboratory,
University of Illinois Urbana-Champaign, Urbana, IL, USA}

\begin{abstract}
The ability to distinguish quantum states is central to many quantum cryptographic protocols, yet limitations arise when restrictions are placed on the allowed measurements. In this work, we investigate maximum-confidence discrimination of geometrically uniform (GU) quantum states by considering global, separable, and local measurements. 
For ensembles of two identical copies of pure GU qubit states, we show that the global maximum confidence is always simultaneously attainable for every state by a single one-way LOCC measurement, whereas the minimum inconclusive probability may depend on the measurement class. In particular, the double BB84 ensemble exhibits a strict separation between global and separable measurements in maximum-confidence discrimination, demonstrating nonlocality without entanglement (NLWE), despite the absence of NLWE in minimum-error discrimination of the same ensemble. We further show that two rounds of classical communication are sufficient to attain the separable optimum, which cannot be achieved by one-way communication. For general two-copy geometrically uniform ensembles of pure qubit states, we relate the minimum inconclusive probability of separable measurements to the concurrence of the globally optimal measurement operators, deriving analytical bounds on the minimum inconclusive probabilities attainable by separable and one-way LOCC measurements. Our results demonstrate that the emergence of NLWE and the hierarchy of quantum measurements depend on the figure of merit in quantum state discrimination.

\end{abstract}

\section{Introduction}
Quantum state discrimination lies at the heart of many protocols in quantum cryptography and communication, where security often relies on the impossibility of perfectly distinguishing nonorthogonal quantum states \cite{Bennett1984,Bennett1992,Scarani2009}. As a result, state discrimination has been studied extensively since the early development of quantum information theory, and several well-known methods have emerged. Minimum-error discrimination (MED), for example, was first studied in the 1970s \cite{Holevo1973,Yuen1975,Helstrom1976} and seeks to minimize the probability of an erroneous result. Unambiguous discrimination (UD) was developed shortly after \cite{Ivanovic1987,Peres1998} and never produces an erroneous result, at the cost of a nonzero probability of obtaining an inconclusive result. Maximum-confidence discrimination (MCD) was proposed as an intermediate strategy which instead maximizes the posterior probability that a particular state was prepared given the corresponding measurement outcome \cite{Croke2006}. Similar to UD, a maximum-confidence measurement (MCM) may require a nonzero probability of an in inconclusive outcome for completeness. MCD is applicable to both linearly independent and linearly dependent ensembles, and has applications in the certification of quantum measurements \cite{Flatt2022}.

Much of the existing literature on MCD has focused on maximizing confidence 
and subsequently minimizing the inconclusive rate while preserving the 
maximum confidence \cite{Herzog2009,Jimenez2011,Herzog2012,Lee2022}. More recently, MCD has been studied under locality restrictions, 
with conditions identified under which the globally optimal confidence 
cannot be attained by local operations and classical communication 
(LOCC) \cite{Ha2024}. MCD has also been used to 
certify entangled measurements using unentangled input 
states in noisy scenarios \cite{LeeBae2026}. However, even when the globally optimal 
confidence is attainable by LOCC, locality restrictions may affect the minimum inconclusive probability required to attain it. This motivates the study of measurement hierarchies in MCD beyond optimization of the confidence.

The role of the discrimination criterion itself has recently been highlighted in the context of nonlocality without entanglement (NLWE) \cite{Peres1991,Bennett1999,Chitambar2013,Chitambar2014}.
Murshid et al. showed that the same ensemble can exhibit different nonlocal behavior depending on the discrimination measure \cite{Murshid2026}. Here, we use NLWE to describe situations in which LOCC cannot attain the global optimum for an ensemble of product states. We also investigate the separation between global and separable measurements, and ask whether distinctions between measurement classes may arise in MCD, where none appear in MED.

The objective of this work is to understand how locality restrictions affect the optimal performance of MCD, and to identify conditions under which separations between measurement classes arise. Characterizing these separations is generally a difficult problem. To simplify the problem, we focus on geometrically uniform (GU) ensembles, whose symmetries allow us to exploit covariance of the optimal measurements. While MCMs have previously been studied for cyclically symmetric ensembles \cite{Jimenez2011,Herzog2012}, we consider more general group-generated ensembles. In Section \ref{sec:GU MCM}, we obtain analytical expressions for the globally optimal confidence, minimum inconclusive probability, and corresponding measurement operators for equiprobable pure-state GU ensembles. In particular, when the group representation is irreducible on the ensemble support, we show that the pretty-good measurement is a globally optimal MCM.

In Section \ref{sec: bb84}, we consider the discrimination of two identical copies of an unknown qubit state under locality restrictions, using the double BB84 ensemble as an illustrative example, with results presented in Table \ref{table:double_bb84_mcm}. While the globally optimal MED for the double BB84 ensemble can be implemented using local operations without communication, MCD exhibits a strict hierarchy between global, separable, and one-way LOCC measurements in the inconclusive probability required to attain the globally optimal confidence. Thus, NLWE emerges in MCD despite its absence in MED of the same ensemble. We further show that two rounds of classical communication in LOCC suffice to attain the optimal separable measurement, whereas one-way LOCC does not. 
\begin{table}[t]
\setlength{\tabcolsep}{10pt}
\centering
\renewcommand{\arraystretch}{1.3}

\begin{tabular}{lcc}
\hline
Measurement class & Confidence $C_g$ & Inconclusive rate $Q$ \\
\hline
Global & $\frac{3}{4}$ & $\frac{1}{4}$ \\
SEP & $\frac{3}{4}$ & $\frac{1}{2}$ \\
$\mathrm{LOCC}_2$ & $\frac{3}{4}$ & $\frac{1}{2}$ \\
$\mathrm{LOCC}_1$ & $\frac{3}{4}$ & $\frac{5}{8}$ \\
\hline
\end{tabular}

\caption{Optimal performance of different measurement classes in maximum-confidence discrimination of the double BB84 ensemble.}
\label{table:double_bb84_mcm}
\end{table}

Motivated by these observations, we extend our results to general ensembles of two-copy pure GU qubit states. In Section \ref{sec: general two copy}, we show that the globally optimal confidence is always attainable by separable and LOCC measurements. Any separation between these measurement classes therefore arises from the inconclusive rate in an MCM, rather than the confidence itself. We characterize the structure of separable MCMs and derive analytical bounds on the minimum inconclusive probabilities attainable by separable and LOCC measurements. These bounds depend only on the spectrum of the average ensemble state and the entanglement of the globally optimal measurement operators, quantified by their concurrence. In particular, we establish a direct connection between the concurrence of the globally optimal measurement directions and the antisymmetric contribution required to construct separable measurements, with more highly entangled measurement directions corresponding to greater antisymmetric contributions. We examine these results for two families of ensembles: ensembles whose averaged state is maximally mixed on the symmetric subspace, and cyclic equatorial ensembles.

\section{Maximum-confidence discrimination of geometrically uniform ensembles}\label{sec:GU MCM}
In this section, we characterize MCMs that minimize inconclusive probability for geometrically uniform ensembles.

\subsection{Maximum-confidence measurements}
  Let $\mc{G}$ be a finite group with a unitary representation $\{U_g\}_{g\in \mc{G}}$ on a Hilbert space $\mc{H}$.  Throughout this work, we consider equiprobable pure state geometrically uniform (GU) ensembles $\mc{S} = \{q_g,\rho_g\}_{g\in\mc{G}}$ where $q_g = 1/|\mc{G}|$ and 
$\rho_g=\op{\psi_g}{\psi_g}$ with $\ket{\psi_g} = U_g \ket{\psi_1}$ for a fixed seed state $\rho_1$.

Consider a POVM $\{M_0, M_g\}_{g \in \mc{G}}$ where outcome $g$ corresponds to guessing that state $\rho_g$ was prepared, and outcome $0$ corresponds to an inconclusive result. The inconclusive operator is defined as $M_0 = \id - \sum_g M_g$. The maximum confidence is given by
\begin{align}
    \label{eq:Confidence}
    C_g=\max_{M_g\geq 0}
    \frac{q_g\tr[\rho_g M_g]}{\tr[\rho M_g]},
\end{align}
where $\rho=\sum_g q_g\rho_g$ is the average state of the ensemble and optimization is performed over operators satisfying $\tr[\rho M_g]>0$. Since confidence is invariant under positive rescaling of the conclusive measurement operators, we may omit the constraint $M_g \preceq \id$.

An MCM is a POVM for which each conclusive operator $M_g$ attains the maximum confidence in Eq. \eqref{eq:Confidence}. Throughout this work, attainment of the maximum confidence refers to the simultaneous attainment of $C_g$ for every $g$ by a single POVM. Among all such measurements, we refer to those minimizing the inconclusive probability $Q = \tr[\rho M_0]$ as optimal MCMs.

For pure-state ensembles, Croke et al. \cite{Croke2006} showed that the maximum confidence is given by $
    C_g = q_g \tr[\rho^{-1}\rho_g]$
which is attained by conclusive measurement operators proportional to $\rho^{-1}\rho_g \rho^{-1}$, where the inverse of $\rho$ is taken on its support.
We now exploit the group symmetry of GU ensembles to further characterize the maximum confidence and conclusive measurement operators. Since the average state is invariant under the group action, its inverse on the ensemble support is also invariant. Consequently, the maximum confidence is identical for each state in the ensemble. Averaging over the group,
\begin{align}
\label{eq: trace invrho rhog}
    \tr[\rho^{-1} \rho_1] = \frac{1}{|\mc{G}|} \sum_g \tr[\rho^{-1} \rho_g] = \tr[\rho^{-1} \rho]= d,
\end{align}
where $d = \mathrm{dim}\;\mathrm{supp}(\rho)$. Thus, the maximum confidence is given by
\begin{align}
    \label{eq:gu confidence}
    C_g = \frac{d}{|\mc{G}|}.
\end{align}
Similar results have been obtained for cyclic GU ensembles in \cite{Jimenez2011, Herzog2012}. Interestingly, the maximum confidence depends only on the number of states in the ensemble and the dimension of the ensemble support, rather than the particular arrangement of states. Ensembles achieving identical maximum confidences may nevertheless require different inconclusive probabilities to do so.

On the ensemble support, the measurement direction attaining the maximum confidence is uniquely determined for each state. We denote the corresponding rank-one projectors 
and their normalized vectors by
\begin{align}
    \label{eq:pure state POVM}
    \Pi_g &= \op{\phi_g}{\phi_g},\\
    \label{eq: phi def}
    \ket{\phi_g} &= \frac{\rho^{-1}\ket{\psi_g}}{||\rho^{-1}\ket{\psi_g}||}.
\end{align}
Since confidence is invariant under positive rescaling of the conclusive measurement operators, the conclusive POVM 
elements of an MCM can be written as
\begin{align}
    M_g=a_g\Pi_g, ~a_g > 0
\end{align}
where the coefficients $a_g$ are the weighting factors associated with each measurement direction. These coefficients can be further optimized depending on the figure of merit.

\subsection{MCM with the minimum inconclusive probability}

With the maximum confidence and corresponding conclusive measurement directions determined, it remains to minimize the inconclusive probability.
Optimization of $\sum_g a_g \tr[\rho \Pi_g]$ can be simplified by exploiting the symmetry of the GU ensemble.
The invariance of $\rho^{-1}$ under the group action also implies that the conclusive operators in Eq. \eqref{eq:pure state POVM} exhibit group covariance, $\Pi_g = U_g \Pi_1 U_g^\dag$.
It follows that the contribution of $\tr[\rho \Pi_g]$ is independent of $g$. Minimizing the inconclusive probability reduces to maximizing the sum of the conclusive weights,
\begin{equation}
\begin{aligned}
    \label{eq:gu inconclusive opt}
    \max_{\{a_g\}} \quad &\sum_{g\in \mc{G}} a_g  \\
    \text{subject to} \quad  &a_g \geq 0, ~~ \forall g \in \mathcal{G}, \\
    &\mathbb{I} - \sum_g a_g \Pi_g \succeq 0.
\end{aligned}
\end{equation}



\begin{prop}
\label{prop: MCM Q}
    For an equiprobable pure-state GU ensemble, the minimum inconclusive probability of an MCM is given by
    \begin{align}
        \label{eq:reducible Q}
        Q = 1 - d \lambda_{\min}(\rho),
    \end{align}
    where $\lambda_{\min}(\rho)$ denotes the smallest nonzero eigenvalue of $\rho$.
\end{prop}


\begin{proof}
Since the conclusive projectors are covariant under the group action, averaging an optimal MCM over the group preserves both its confidence and inconclusive probability. The resulting measurement has uniform conclusive weights $a_g = a$. Therefore, without loss of generality, we may consider conclusive operators of the form $M_g = a \rho^{-1} \rho_g \rho^{-1} / \tr[\rho^{-2} \rho_g]$. Using the definition of the average state, the completeness condition becomes 
\begin{align*}
    \sum_g M_g = \frac{a |\mc{G}|}{\tr[\rho^{-1}]} \rho^{-1} \preceq \id
\end{align*} Minimizing the inconclusive probability is therefore equivalent to maximizing $a$. The optimal coefficient is then given by the largest eigenvalue of $\rho^{-1}$, or equivalently, the smallest nonzero eigenvalue of $\rho$, yielding $a = \lambda_{\min}(\rho)\tr[\rho^{-1}] / |\mc{G}|$. An optimal MCM is accordingly given by
\begin{align}
    \label{eq: globally optimal ag Mg}
   M_g = \frac{\lambda_{\min}(\rho)}{|\mc{G}|}\rho^{-1} \rho_g \rho^{-1}.
\end{align}
The optimal inconclusive operator is thus $M_0 = \id - \lambda_{\min}(\rho) \rho^{-1}$,
and the minimum inconclusive probability satisfies $Q = 1 - d\lambda_{\min}(\rho)$.
\end{proof}

While the maximum confidence is determined entirely by the number of states and dimension of the ensemble support, the minimum inconclusive probability depends on the spectrum of the average state. In particular, a smaller minimum nonzero eigenvalue corresponds to a larger inconclusive rate required to attain the maximum confidence for each state.

The structure of the optimal MCM closely resembles that of the square-root measurement, also known as the \textit{pretty-good measurement} (PGM) \cite{Hausladen1994},
$E_g=\frac{1}{|\mc{G}|}\rho^{-1/2} \rho_g \rho^{-1/2}$.
The PGM is known to be optimal for MED of pure-state GU ensembles \cite{Eldar2004,Zhou2025}. We now identify a condition under which the PGM is also optimal for MCD.


\begin{cor}
\label{cor: irrep}
    If the representation $\{U_g\}_{g\in \mc{G}}$ is irreducible on the ensemble support, then the pretty-good measurement is an optimal MCM and achieves zero inconclusive probability.
\end{cor}

\begin{proof}
     Since the average state $\rho$ commutes with every $U_g$, Schur's lemma implies that $\rho = \id/d$ on the ensemble support. It follows that $\lambda_{\min}(\rho) = 1/d$, and by Proposition \ref{prop: MCM Q}, $Q=  0$.
    Additionally, since $\rho^{-1} = d \id$, the elements of a globally optimal conclusive POVM reduce to
        \begin{align*}
            M_g = \frac{d}{|\mc{G}|} \rho_g.
        \end{align*}
    However, the POVM for the PGM also reduces to $E_g = d\rho_g / |\mc{G}|$. Therefore, the PGM simultaneously realizes optimal MCD and MED.
\end{proof}

Although MED and MCD are generally distinct discrimination strategies, Corollary \ref{cor: irrep} identifies a family of ensembles for which their optima are realized by the same PGM. In the following section, we investigate how locality restrictions affect the optimal performance of these strategies.

\section{Maximum-confidence discrimination of the double BB84 ensemble under different locality restrictions}\label{sec: bb84}

In Section \ref{sec:GU MCM}, we characterized globally optimal MCMs for equiprobable pure-state GU ensembles. We now investigate how the optimality of these measurements is affected by locality restrictions. In particular, we consider a bipartite discrimination task in which two spatially separated parties, Alice and Bob, each receive one copy of an unknown pure state. Their objective is to identify the prepared state using measurements subject to various locality restrictions.

We compare the performance of global measurements (GLOBAL), separable measurements (SEP), and measurements implementable by local operations and classical communication (LOCC). Within LOCC, we distinguish between the classes of local operations without classical communication (LO), one-way LOCC ($\mathrm{LOCC}_1$), and LOCC with two rounds of classical communication ($\mathrm{LOCC}_2$). In LO, Alice and Bob perform independent local measurements without communicating, and their final guess is determined by a joint classical post-processing of their outcomes. In contrast, classical communication allows subsequent local measurements to depend on previously obtained outcomes. These measurements satisfy the following relationships
\begin{align*}
    \mathrm{LO} \subseteq \mathrm{LOCC}_1 \subseteq \mathrm{LOCC}_2 \subseteq \mathrm{LOCC} \subseteq \mathrm{SEP} \subseteq \mathrm{GLOBAL}.
\end{align*}
Throughout this paper, superscripts indicate the measurement class with respect to which a given quantity is optimized.

We use the double BB84 ensemble to illustrate how locality restrictions affect the optimal performance of MED and MCD.
This complements the recent findings of 
Ref.~\cite{Murshid2026}, which identified ensembles that exhibit NLWE in MED but not in UD. Since MCD generalizes UD, our result 
demonstrates a complementary phenomenon in a broader discrimination framework.

\subsection{Minimum-error discrimination of the double BB84 ensemble}\label{sub: bb84}

The double BB84 ensemble consists of two identical copies of the eigenstates of the Pauli operators $\sigma_z$ and $\sigma_x$,
\begin{align}
\ket{\psi_1}=\ket{0},\;\;\;\;\; \ket{\psi_2}=\ket{+},\;\;\;\;\; \ket{\psi_3}=\ket{1}, \;\;\;\;\;\ket{\psi_4}=\ket{-}.
\end{align}
We consider the equiprobable ensemble $\mc{S} = \{\frac{1}{4}, \rho_g\}$, where $
\rho_g = \op{\Psi_g}{\Psi_g}$ and $\ket{\Psi_g}=\ket{\psi_g}^{\otimes 2}$.
The ensemble is cyclically generated by $U \otimes U$ where $U = e^{-i \pi \sigma_y/4}$.
The double BB84 ensemble is therefore geometrically uniform, and the results of Section \ref{sec:GU MCM} apply.

\begin{prop}
\label{prop: bb84 MED}
    The double BB84 ensemble does not exhibit NLWE in minimum-error discrimination. The globally optimal guessing probability is attainable by LO.
\end{prop}

\begin{proof} Since the double BB84 ensemble is an equiprobable pure-state GU ensemble, the PGM is optimal for MED \cite{Zhou2025}, yielding  
$
\ps^{(G)}=(3+2 \sqrt{2})/8$.
To attain this probability by LO, Alice and Bob independently perform the following projective measurements that produce outcomes $a,b \in \{+,-\}$,
\begin{align}
    A_{\pm}= \frac{1}{2}\Bigg(\id \pm \frac{\sigma_z + \sigma_x}{\sqrt{2}} \Bigg), ~  B_{\pm}= \frac{1}{2}\Bigg(\id \pm \frac{\sigma_z - \sigma_x}{\sqrt{2}} \Bigg).
\end{align}
Their outcomes are jointly post-processed such that
\bea
(+,+) \rightarrow 1, ~(+,-) \rightarrow 2, ~(-,-) \rightarrow 3, ~(-,+) \rightarrow 4.
\eea
By symmetry, the probability of correctly identifying each state is identical. The resulting success probability is therefore
\begin{align}
\ps^{(LO)}=\tr[\rho_1 (A_+\otimes B_+)]
=\frac{1}{8}(3+2 \sqrt{2})=\ps^{(G)}\notag
\end{align}
Therefore, in the task of MED, NLWE does not appear, and we find $\mathrm{LO=GLOBAL}$. 
\end{proof}

\subsection{NLWE appears in maximum-confidence discrimination of the double BB84 ensemble}
\label{sub:nlwe bb84}

Proposition \ref{prop: bb84 MED} establishes that locality restrictions do not affect the optimal performance of MED for the double BB84 ensemble. We now investigate whether this property persists when the figure of merit is instead the confidence. We show that although the globally optimal confidence is attainable by separable measurements, they require a greater minimum inconclusive probability than global measurements.

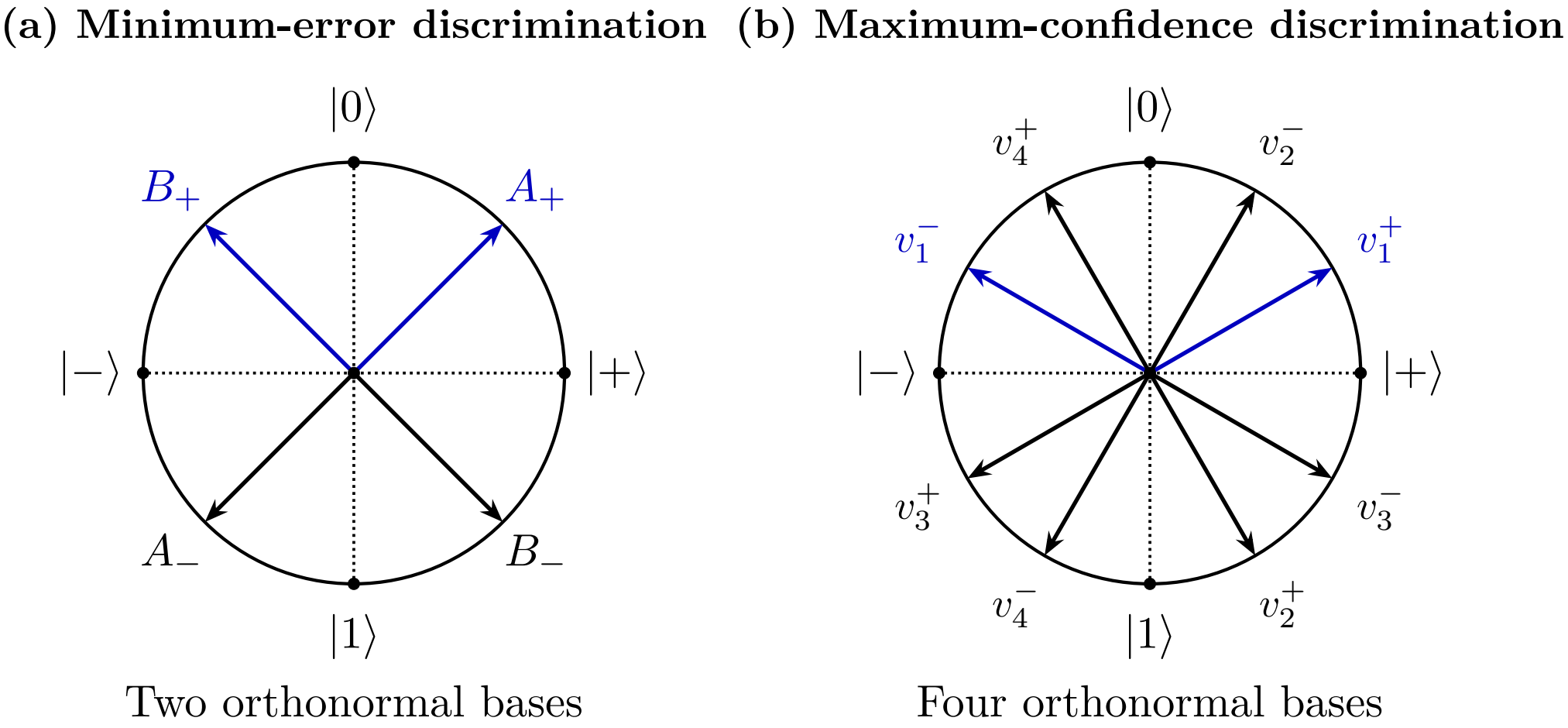
\begin{figure*}[]
\centering
\begin{tikzpicture}[
    font=\normalsize,
    state/.style={
        densely dotted,
        black,
        line width=0.7pt
    },
    ray/.style={
        black,
        line width=1pt,
        -{Stealth[length=2mm]}
    },
    selected/.style={ray,blue!75!black}
]

\def\R{1.8}

\begin{scope}

    \node[font=\small\bfseries] at (0,2.95)
        {(a) Minimum-error discrimination};

    \draw[thick] (0,0) circle (\R);

    \foreach \angle/\ketlabel in {
        90/0, 0/+, 270/1, 180/-
    }{
        \draw[state] (0,0) -- (\angle:\R);
        \fill (\angle:\R) circle (1.5pt);
        \node at (\angle:{\R+0.45})
            {$\ket{\ketlabel}$};
    }

    \draw[selected] (0,0) -- (45:\R);
    \draw[ray] (0,0) -- (225:\R);

    \node[blue!75!black]
        at (45:{\R+0.4}) {$A_+$};

    \node[black]
        at (225:{\R+0.4}) {$A_-$};

    \draw[selected] (0,0) -- (135:\R);
    \draw[ray] (0,0) -- (315:\R);

    \node[blue!75!black]
        at (135:{\R+0.4}) {$B_+$};

    \node[black]
        at (315:{\R+0.4}) {$B_-$};

    \fill (0,0) circle (1.5pt);

    \node at (0,-2.8)
        {Two orthonormal bases};

\end{scope}

\begin{scope}[xshift=6.8cm]

    \node[font=\small\bfseries] at (0,2.95)
        {(b) Maximum-confidence discrimination};

    \draw[thick] (0,0) circle (\R);

    \foreach \angle/\ketlabel in {
        90/0, 0/+, 270/1, 180/-
    }{
        \draw[state] (0,0) -- (\angle:\R);
        \fill (\angle:\R) circle (1.5pt);
        \node at (\angle:{\R+0.45})
            {$\ket{\ketlabel}$};
    }

    \foreach \g/\angle in {
        1/90, 2/0, 3/270, 4/180
    }{

        \pgfmathsetmacro{\plusangle}{\angle-60}
        \pgfmathsetmacro{\minusangle}{\angle+60}

        \ifnum\g=1

            \draw[selected] (0,0) -- (\plusangle:\R);
            \draw[selected] (0,0) -- (\minusangle:\R);

            \node[blue!75!black,font=\small]
                at (\plusangle:{\R+0.48})
                {$v_{\g}^{+}$};

            \node[blue!75!black,font=\small]
                at (\minusangle:{\R+0.48})
                {$v_{\g}^{-}$};

        \else

            \draw[ray] (0,0) -- (\plusangle:\R);
            \draw[ray] (0,0) -- (\minusangle:\R);

            \node[black,font=\small]
                at (\plusangle:{\R+0.48})
                {$v_{\g}^{+}$};

            \node[black,font=\small]
                at (\minusangle:{\R+0.48})
                {$v_{\g}^{-}$};

        \fi
    }

    \fill (0,0) circle (1.5pt);

    \node at (0,-2.8)
        {Four orthonormal bases};

\end{scope}

\end{tikzpicture}

\caption{Local measurement directions for the double BB84
ensemble.
(a) The two orthonormal bases defining Alice's and Bob's
optimal MED measurements.
(b) The eight local measurement directions
$\ket{v_g^\pm}$ in Eq. \eqref{eq: vg_pm} defining the
separable conclusive MCM operators, which form four
orthonormal bases.
Blue arrows highlight the local measurement directions
associated with guessing state $1$.}

\label{fig:MED_MCM_BB84}
\end{figure*}

The average state of the double BB84 ensemble is supported on the three-dimensional symmetric subspace of $\mathbb{C}^2 \otimes \mathbb{C}^2$, denoted $\mathrm{Sym}^2(\mathbb{C}^2)$ and admits the spectral decomposition
\bea
\rho=\frac{1}{2}\ketbra{\Phi^+} +\frac{1}{4}\ketbra{\Phi^-}+\frac{1}{4}\ketbra{\Psi^+},
\eea
where $\ket{\Phi^{\pm}}=(\ket{00}\pm \ket{11})/\sqrt{2}$ and $\ket{\Psi^\pm}=(\ket{01}\pm\ket{10})/\sqrt{2}$ are the Bell states.  Since $d=3$ and $\lambda_{\min}=1/4$, the results of Section \ref{sec:GU MCM} yield
\bea
C^{(G)}=\frac{3}{4}, \qquad Q^{(G)}=\frac{1}{4}.
\eea
The globally optimal measurement directions defined in \eqref{eq: phi def} are given by
$
\ket{\phi_g}
= (3 \ket{\psi_g}\otimes \ket{\psi_g}-\ket{\psi_g^\perp}\otimes \ket{\psi_g^\perp})/\sqrt{10}.$
Using the optimal measurements constructed in the proof of Proposition \ref{prop: MCM Q}, we find
\bea
M_g^{(G)}=\frac{5}{8}\Pi_g, ~M_0^{(G)}=\frac{1}{2}\ketbra{\Phi^+}+\ketbra{\Psi^-}.
\eea

Notably, the optimal conclusive measurement directions are entangled, despite the ensemble consisting entirely of product states. However, since the ensemble is supported on the symmetric subspace, incorporating an antisymmetric component allows us to construct product measurement directions that attain the same maximum confidence. In particular, we obtain 
\begin{align}
\label{eq: wg_pm}
\ket{w_g^{\pm}}
=\sqrt{\frac{5}{8}}\ket{\phi_g}
\pm\sqrt{\frac{3}{8}}\ket{\Psi^-} =\ket{v_g^\mp}\otimes\ket{v_g^\pm}.
\end{align}
where
\bea
\label{eq: vg_pm}
\ket{v_g^{\pm}}=\frac{1}{2}(\sqrt{3}\ket{\psi_g}\pm\ket{\psi_g^\perp}),
\eea
and we denote the corresponding projectors $\Pi_g^\pm = \op{v_g^\pm}{v_g^\pm}$. As illustrated in Fig. \ref{fig:MED_MCM_BB84}, these eight distinct local measurement directions form four orthonormal bases.

\begin{prop}
    \label{prop: bb84 SEP}
    For the double BB84 ensemble, the globally optimal confidence $C_g = 3/4$ is attainable by separable measurements with minimum inconclusive probability $Q^{(S)} = 1/2$.
\end{prop}




\noindent The proof is provided in Appendix \ref{appendix: prop 3.2}. Although incorporating an antisymmetric component preserves the maximum confidence, positivity of the inconclusive operator restricts the allowed conclusive weights. This demonstrates a strict separation between global and separable measurements in MCD, despite the absence of such a separation in MED of the same ensemble. Hence, NLWE depends on the discrimination measure. 
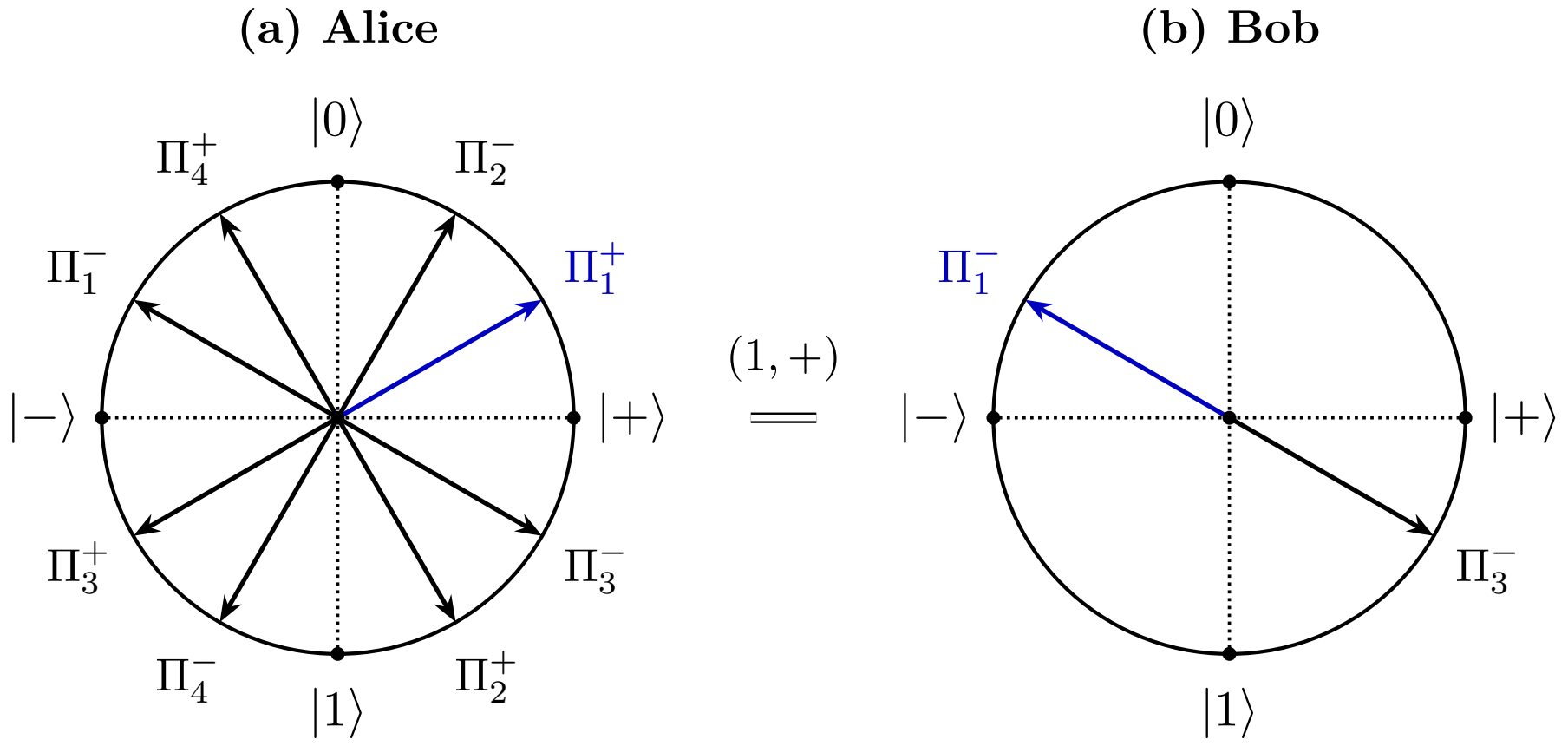
\begin{figure*}[]
\centering
\begin{tikzpicture}[
    font=\normalsize,
    state/.style={
        black,
        densely dotted,
        line width=0.7pt
    },
    ray/.style={
        black,
        line width=1pt,
        -{Stealth[length=2mm]}
    },
    selected/.style={
        ray,
        blue!75!black
    },
    classical/.style={
        draw=black,
        double=white,
        double distance=1.4pt,
        line width=0.45pt
    }
]

\def\R{1.8}

\begin{scope}

    \node[font=\small\bfseries] at (0,2.95)
        {(a) Alice};

    \draw[thick] (0,0) circle (\R);

    \foreach \angle/\ketlabel in {
        90/0, 0/+, 270/1, 180/-
    }{
        \draw[state] (0,0) -- (\angle:\R);
        \fill (\angle:\R) circle (1.5pt);

        \node at (\angle:{\R+0.45})
            {$\ket{\ketlabel}$};
    }

    \foreach \g/\angle in {
        1/90, 2/0, 3/270, 4/180
    }{

        \pgfmathsetmacro{\plusangle}{\angle-60}
        \pgfmathsetmacro{\minusangle}{\angle+60}

        \ifnum\g=1\relax

            \draw[selected]
                (0,0) -- (\plusangle:\R);

            \node[blue!75!black,font=\small]
                at (\plusangle:{\R+0.48})
                {$\Pi_{\g}^{+}$};

        \else

            \draw[ray]
                (0,0) -- (\plusangle:\R);

            \node[font=\small]
                at (\plusangle:{\R+0.48})
                {$\Pi_{\g}^{+}$};

        \fi

        \draw[ray]
            (0,0) -- (\minusangle:\R);

        \node[font=\small]
            at (\minusangle:{\R+0.48})
            {$\Pi_{\g}^{-}$};
    }

    \fill (0,0) circle (1.5pt);

\end{scope}


\draw[classical,font=\small] (3.15,0)--(3.65,0)
    node[midway,above=4pt] {$(1,+)$};

\begin{scope}[xshift=6.8cm]

    \node[font=\small\bfseries] at (0,2.95)
        {(b) Bob};

    \draw[thick] (0,0) circle (\R);

    \foreach \angle/\ketlabel in {
        90/0, 0/+, 270/1, 180/-
    }{
        \draw[state] (0,0) -- (\angle:\R);
        \fill (\angle:\R) circle (1.5pt);

        \node at (\angle:{\R+0.45})
            {$\ket{\ketlabel}$};
    }

    \draw[selected]
        (0,0) -- (150:\R);

    \node[blue!75!black,font=\small]
        at (150:{\R+0.48})
        {$\Pi_1^-$};

    \draw[ray]
        (0,0) -- (330:\R);

    \node[font=\small]
        at (330:{\R+0.48})
        {$\Pi_3^-$};

    \fill (0,0) circle (1.5pt);

\end{scope}

\end{tikzpicture}

\caption{One-way LOCC protocol attaining the globally
optimal confidence for the double BB84 ensemble.
(a) Alice performs the eight-outcome POVM
$\{\Pi_g^\pm/4\}$ and communicates her outcome
to Bob.
(b) Conditioned on Alice's outcome $(1,+)$, Bob performs
the projective measurement
$\{\Pi_1^-,\Pi_3^-\}$, where the former outcome
identifies state $1$ with maximum confidence and
the latter yields an inconclusive result.
Blue arrows highlight a measurement branch corresponding
to guessing state $1$.
The double line represents classical communication.}

\label{fig:BB84_LOCC1}
\end{figure*}

\subsection{The advantage of two-way classical communication}
Proposition \ref{prop: bb84 SEP} establishes that locality restrictions can affect the optimal performance of MCD even when they do not affect the performance of MED. To investigate further separations, we ask whether the optimal separable MCM can be implemented by LOCC. We first consider $\mathrm{LOCC}_1$, before examining whether additional rounds of communication affect the minimum inconclusive probability.

\begin{prop}
    \label{prop: bb84 LOCC1}
    For the double BB84 ensemble, the optimal confidence $C_g = 3/4$ is attainable by one-way LOCC with minimum inconclusive probability $Q^{(\mathrm{LOCC}_1)} = 5/8$.
\end{prop}

\noindent The proof is provided in Appendix \ref{appendix: prop 3.3}. The optimal one-way $\mathrm{LOCC}$ protocol is illustrated in Fig. \ref{fig:BB84_LOCC1}. Alice performs an eight-outcome POVM with elements $\frac{1}{4}\Pi_g^\pm$ and communicates her outcome $(g,\pm)$ to Bob, who then performs the projective measurement $\{\Pi_g^\mp, \id - \Pi_g^\mp\}$. The first outcome identifies state $g$ with maximum confidence, while the second indicates an inconclusive result.

The separation between separable and one-way LOCC measurements arises from the distinctness of the eight local measurement directions defined in Section \ref{sub:nlwe bb84}. Each conclusive outcome of Alice's measurement uniquely determines Bob's subsequent measurement, and which state Bob can identify with maximum confidence. Completeness of Alice's measurement imposes additional restrictions on the conclusive weights.



The strict separation $Q^{(S)} < Q^{(\mathrm{LOCC}_1)}$ raises the question of whether additional rounds of LOCC can attain the optimal confidence at a reduced inconclusive rate. Remarkably, we show that a single additional round of communication suffices to attain the separable optimum.

\begin{prop}
\label{prop: locc2=sep}
    For the double BB84 ensemble, the globally optimal confidence $C_g = 3/4$ is attainable by two-way LOCC with minimum inconclusive probability 
    $ Q^{(\mathrm{LOCC}_2)} = Q^{(S)} = 1/2$.
\end{prop}
\begin{figure}[!t]
\centering
\resizebox{\linewidth}{!}{%
\begin{tikzpicture}[
    font=\small,
    state/.style={
        black,
        densely dotted,
        line width=0.45pt
    },
    ray/.style={
        black,
        line width=1pt,
        -{Stealth[length=2mm]}
    },
    selected/.style={
        ray,
        blue!75!black
    },
    classical/.style={
        draw=black,
        double=white,
        double distance=1.4pt,
        line width=0.45pt
    },
    heading/.style={font=\small\bfseries},
    mlabel/.style={font=\footnotesize}
]

\def\R{1.55}

\pgfmathsetmacro{\rstrength}{1/sqrt(2)}
\pgfmathsetmacro{\finalangle}{45+2*atan((1+sqrt(2))*tan(52.5))}
\pgfmathsetmacro{\sweight}{(1-1/sqrt(3))/2}
\pgfmathsetmacro{\tweight}{(1+1/sqrt(3))/2}

\newcommand{\blochdisk}{
    \draw[line width=0.65pt] (0,0) circle (\R);
    \draw[state] (-\R,0)--(\R,0);
    \draw[state] (0,-\R)--(0,\R);
    \fill (0,0) circle (1pt);
}


\begin{scope}

\blochdisk

\node[heading] at (0,2.15)
    {(a) Alice (round 1)};

\foreach \a/\lab in {
    90/{|0\rangle},
    0/{|+\rangle},
    270/{|1\rangle},
    180/{|-\rangle}
}{
    \fill (\a:\R) circle (1.1pt);
    \node[font=\scriptsize]
        at (\a:{\R+0.27}) {$\lab$};
}

\draw[state] (225:\R)--(45:\R);

\draw[selected]
    (0,0)--(45:{\rstrength*\R});

\draw[ray]
    (0,0)--(225:{\rstrength*\R});

\node[mlabel,blue!75!black]
    at (0.95,0.48) {$A_+$};

\node[mlabel]
    at (-0.95,-0.48) {$A_-$};

\end{scope}

\draw[classical] (2.25,0)--(2.75,0)
    node[midway,above=4pt,font=\footnotesize] {$+$};


\begin{scope}[xshift=5cm]

\blochdisk

\node[heading] at (0,2.15) {(b) Bob};

\draw[ray] (0,0)--(60:\R);
\draw[selected] (0,0)--(30:\R);
\draw[ray] (0,0)--(150:\R);
\draw[ray] (0,0)--(300:\R);

\node[mlabel,anchor=south west,inner sep=2pt]
    at (60:\R) {$\Pi_2^-$};

\node[mlabel,blue!75!black,anchor=west,inner sep=2pt]
    at (30:\R) {$\Pi_1^+$};

\node[mlabel,anchor=south east,inner sep=2pt]
    at (150:\R) {$\Pi_1^-$};

\node[mlabel,anchor=north west,inner sep=2pt]
    at (300:\R) {$\Pi_2^+$};

\fill[black]
    (60:{\sweight*\R}) circle (1.5pt);

\fill[blue!75!black]
    (30:{\sweight*\R}) circle (1.5pt);

\fill[black]
    (150:{\tweight*\R}) circle (1.5pt);

\fill[black]
    (300:{\tweight*\R}) circle (1.5pt);

\end{scope}

\draw[classical] (7.25,0)--(7.75,0)
    node[midway,above=4pt,font=\footnotesize] {$(1,+)$};


\begin{scope}[xshift=10cm]

\blochdisk

\node[heading] at (0,2.15)
    {(c) Alice (round 2)};

\draw[black,densely dotted,line width=0.65pt]
    (0,0)--(150:\R);

\node[mlabel,black,
      anchor=south east,inner sep=2pt]
    at (150:\R) {$\Pi_1^-$};

\draw[selected]
    (0,0)--(\finalangle:\R);

\draw[ray]
    (0,0)--({\finalangle+180}:\R);

\node[mlabel,blue!75!black,
      anchor=south east,inner sep=2pt]
    at (\finalangle:\R) {$A^{(2)}_{1-}$};

\node[mlabel,anchor=north west,inner sep=2pt]
    at ({\finalangle+180}:\R)
    {$\mathbb I-A^{(2)}_{1-}$};

\node[font=\small] at (0,-2.05)
    {Guess $1$ or $0$};

\end{scope}

\end{tikzpicture}%
}

\caption{
Local measurement directions for the optimal two-way LOCC
maximum-confidence discrimination of the double BB84 ensemble.
(a) Alice performs a weak measurement with strength
$r=1/\sqrt{2}$, represented by the shortened arrows.
(b) Bob performs a conditional four-outcome POVM with dots indicating measurement
weights $s$ and $t$.
(c) Upon receiving Bob's outcome $(1,+)$, Alice performs
the projective measurement
$\{A^{(2)}_{1-},\mathbb I-A^{(2)}_{1-}\}$.
Blue arrows indicate a conclusive branch corresponding
to guessing state $1$, and double lines represent classical
communication.
}
\label{fig:bb84-locc2}
\end{figure}
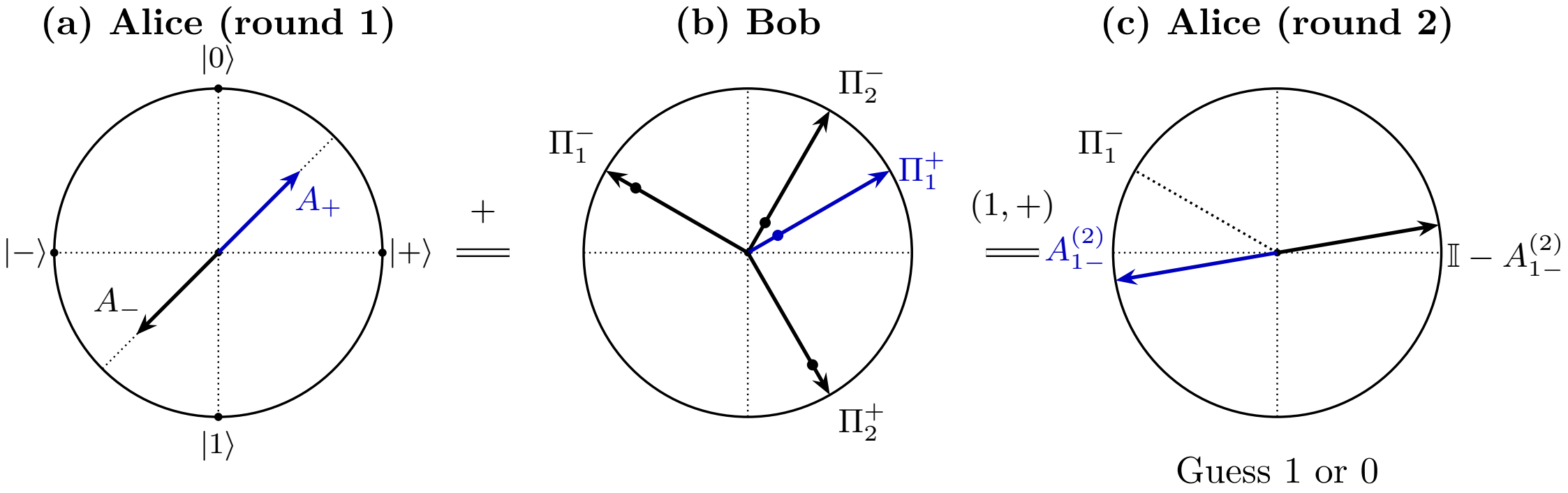

\begin{proof}
    
In a two-way LOCC protocol, Alice first makes a \textit{weak} measurement, leaving information to be extracted by her second measurement conditioned on Bob's outcome. 
Specifically, Alice makes a two-outcome measurement discriminating the two subensembles $S_+=\{\rho_1, \rho_2\}$ and $S_-=\{\rho_3, \rho_4\}$, 
\bea
\label{eq: Alice locc2}
A_{\pm}=\frac{1}{2}(\id \pm r \frac{\sigma_x+\sigma_z}{\sqrt{2}}),
\eea
where $0 <r < 1$ so that $A^{(1)}_{\pm}$ is invertible. Alice implements the measurement using the Lüders instrument. Based on the outcome $a_1 \in \{+,-\}$, Bob makes a four-outcome measurement discriminating the states within the subensemble,
\begin{align}
\label{eq: Bob locc2}
   \mathcal{B}_{+}= \{s \Pi_1^{+}, s \Pi_2^{-}, t \Pi_1^{-}, t \Pi_2^{+}\},  ~ \mathcal{B}_{-}=\{s\Pi_3^{+},s\Pi_4^{-},t\Pi_3^{-},t\Pi_4^{+}\},
\end{align}
where $s=1/2-\sqrt{3}/6$ and $t=1/2+\sqrt{3}/6$, and $\Pi_g^\pm$ are as defined in Eq. \eqref{eq: vg_pm}. The values of $s$ and $t$ are obtained by imposing completeness of Bob's measurement. Upon receiving Bob's outcome $b_1=(g,\pm)$, Alice makes projective measurement
\bea
A^{(2)}_{g\mp|a_1, b_1 } = \frac{A_{a_1}^{-1/2} \Pi_g^{\mp} A_{a_1}^{-1/2}}{\tr[\Pi_{g}^{\mp} A_{a_1}^{-1}]},
\eea
that reverses her earlier operation to make the projector $\Pi_g^{\mp}$ to guess the state $\rho_g$ with maximum confidence. Then, the effective POVM element for guessing $\rho_1$ is
\begin{align}
M_1&=\sqrt{A_+} A^{(2)}_{1-}\sqrt{A_+}\otimes s \Pi_1^++\sqrt{A_+} A^{(2)}_{1+}\sqrt{A_+}\otimes t \Pi_1^{-}\\ &=\frac{s}{\tr[\Pi_1^-A_+^{-1}]} \Pi_1^-\otimes\Pi_1^{+}+\frac{t}{\tr[\Pi_1^+A_+^{-1}]} \Pi_1^+\otimes\Pi_1^-.
\end{align}
The remaining conclusive operators are obtained analogously. The total measurement is illustrated in Fig. \ref{fig:bb84-locc2}. 

By symmetry, $\tr[\rho M_1]=\tr[\rho M_g]$ for all $g$. We find the inconclusive probability in this two-way LOCC protocol in terms of the measurement strength parameter $r$, 
\bea
Q=\frac{1}{2}+\frac{(1-\sqrt{2}r)^2}{2(4-2\sqrt{2}r-r^2)},
\eea
which attains its minimum at $r=1/\sqrt{2}$. Since this coincides with the separable optimum, we conclude that 
$Q^{(\mathrm{LOCC}_2)} = Q^{\mathrm{(S)}}=\frac{1}{2}$. 
\end{proof}

The double BB84 ensemble thus exhibits the measurement hierarchy
\begin{align}
    Q^{(G)} < Q^{(S)} = Q^{(\mathrm{LOCC}_2)} < Q^{(\mathrm{LOCC}_1)},
\end{align}
which is summarized in Table \ref{table:double_bb84_mcm}, and demonstrates that locality restrictions affect MCD while having no affect on optimality of MED. Motivated by these observations, we now examine whether similar separations arise for more general two-copy GU ensembles.

\section{Maximum-confidence discrimination of general two-copy GU ensembles}\label{sec: general two copy}

The results of Section \ref{sec: bb84} demonstrate that locality restrictions can increase the minimum inconclusive probability required to attain the globally optimal confidence, even for ensembles whose optimal MED can be implemented by LOCC. We now investigate whether similar separations arise for more general two-copy GU ensembles. 

Let $\ket{\Psi_g}=\ket{\psi_g}^{\otimes 2}$, where $\ket{\psi_g}=U_g\ket{\psi_1}.$
The corresponding two-copy ensemble is geometrically uniform under
the group representation ${U_g \otimes U_g}_{g \in \mc{G}}$. A key property of such ensembles is that the support of the ensemble state is
contained in the symmetric subspace, $\mathrm{supp}(\rho) \subseteq \mathrm{Sym}^2(\mathbb{C}^2)$. When the ensemble spans the full symmetric subspace, the results of Section \ref{sec:GU MCM} give
\begin{align}
    \label{eq: gu conf}
    C_g = \frac{3}{|\mc{G}|}, ~~Q^{(G)} = 1 - 3\lambda_{\min}(\rho).
\end{align}
We first establish that the simultaneous attainment of the global maximum confidence by one-way LOCC holds for arbitrary ensembles of two-copy pure GU qubit states. 



\begin{prop}
\label{prop:cg=cs=clocc}
    For any equiprobable ensemble of two-copy pure GU qubit states, there exists a one-way LOCC measurement that simultaneously attains the  globally optimal confidence $C_g$ for every $g$.
\end{prop}

\begin{proof}
    Recall from Section \ref{sec:GU MCM} that the globally optimal measurement direction $\ket{\phi_g}$ belongs to the ensemble support, and therefore lives in the symmetric subspace. As illustrated in the double BB84 ensemble, incorporating an antisymmetric component in the measurement directions does not affect the attainable confidence. We consider the normalized vectors
    \begin{align}
    \label{eq: w_g}
        \ket{w_g^{\pm}} = \frac{1}{\sqrt{1 + |\gamma_g|^2}}(\ket{\phi_g} \pm \gamma_g \ket{\Psi^-}),
    \end{align}
    where $\gamma_g \in \mathbb{C}$ is chosen such that $\ket{w_g^\pm}$ are product vectors.
    
    Let $\Phi_g$ denote the symmetric coefficient matrix of $\ket{\phi_g}$, defined by the expansion $\ket{\phi_g}= \sum_{i,j=0}^1 (\Phi_g)_{ij} \ket{i} \otimes \ket{j}$. A nonzero two-qubit vector is a product vector if and only if its coefficient matrix has a vanishing determinant.
    Applying this condition to $\ket{w^{\pm}_g}$, the product vector condition reduces to $\gamma_g^2 = -2 \mathrm{det}(\Phi_g)$,
    thus a choice of $\gamma_g$ always exists such that the conclusive measurement operators are separable. With this choice of $\gamma_g$, $\ket{w_g^\pm}$ may be expressed as 
    \begin{align}
    \label{eq: wg product}
        \ket{w_g^\pm} = \ket{v_g^\mp} \otimes \ket{v_g^\pm},
    \end{align}
    with corresponding local projectors $\Pi_g^\pm = \op{v_g^\pm}{v_g^\pm}$.

    To establish that the globally optimal confidence is simultaneously achievable for all $g$ by one-way $\mathrm{LOCC}$, consider Alice's POVM with conclusive operators $A_g = \Pi_g^- / |\mc{G}|$ and inconclusive operator $A_0 = \id - \sum_g A_g$. As a normalized rank-one projector, we have $\Pi_g^- \leq \id$ for all $g$, and therefore Alice has a valid POVM. Conditioned on Alice's outcome $g$, Bob performs the projective measurement $\{\Pi_g^+, \id - \Pi_g^+\}$. The protocol is conclusive only when Bob obtains the first outcome, yielding conclusive operators
    \begin{align*}
        M_g^{(\mathrm{LOCC}_1)} = \frac{1}{|\mc{G}|}\Pi_g^- \otimes \Pi_g^+ = \frac{1}{|\mc{G}|}\op{w_g^+}{w_g^+}.
    \end{align*}
    By construction, each of these elements attains its respective maximum confidence. We therefore conclude that 
     $ C_g^{(G)} = C_g^{(S)} = C_g^{(\mathrm{LOCC}_1)}$
    simultaneously for all $g$.

\end{proof}

Proposition \ref{prop:cg=cs=clocc} establishes that, for an ensemble of two-copy pure qubit states, any separation between GLOBAL, SEP, and LOCC measurements in MCD must arise from the minimum inconclusive probability rather than the maximum confidence. We now examine how the inconclusive probability depends on the structure of the ensemble, beginning with the case in which the average state is maximally mixed on the symmetric subspace. We then derive general bounds for separable and one-way LOCC measurements.

\subsection{Irreducible representations}\label{sub: irrep}

We first consider two-copy GU ensembles whose average ensemble state is given by
    $\rho = \frac{1}{3}P_{\mathrm{sym}}$
where $P_{\mathrm{sym}}$ is the projector onto $\mathrm{Sym}^2(\mathbb{C}^2)$. In particular, this is satisfied whenever the group representation is irreducible on the symmetric subspace. Corollary \ref{cor: irrep} establishes that PGM is a globally optimal MCM. However, locality restrictions introduce the need for a nonzero inconclusive probability.

\begin{prop}
    \label{prop: irrep}
    For an equiprobable ensemble of two-copy pure GU qubit states satisfying $\rho = P_{\mathrm{sym}}/3$, the globally optimal confidence $C_g = 3/|\mc{G}|$ is attainable with minimum inconclusive probabilities 
        $Q^{(G)} = 0$ and $  Q^{(S)} = Q^{(\mathrm{LOCC}_1)} = 1/3$.
\end{prop}

\begin{proof}
    As the average state is maximally mixed on the symmetric subspace, the results of Section \ref{sec:GU MCM} give $C_g = 3/|\mc{G}|$ and $Q^{(G)} = 0$. In particular, the globally optimal conclusive operators $M_g^{(G)} = (3/|\mc{G}|)\op{\Psi_g}{\Psi_g}$ form a complete POVM on the symmetric subspace. On the full two-qubit Hilbert space, the inconclusive operator $M_0^{(G)} = \op{\Psi^-}{\Psi^-}$ occurs with zero probability. However, the inconclusive operator itself is not separable.

Since $\rho^{-1} = 3P_{\mathrm{sym}}$, the globally optimal measurement direction reduces to $\ket{\phi_g} = \ket{\Psi_g}$. By Proposition ~\ref{prop:cg=cs=clocc} we have $\gamma_g = 0$. Hence, $\ket{\Psi_g}$ is the only product ray in the kernel of $P_{\mathrm{sym}} - \rho_g$. Any separable conclusive operator attaining the optimal confidence must therefore take the same form as the globally optimal measurement, $M_g^{(S)} = a_g \op{\Psi_g}{\Psi_g}$.

Let $F = P_{\mathrm{sym}} - P_{\mathrm{anti}}$ denote the SWAP operator, where $P_{anti}=\ketbra{\Psi^-}$. Since any separable operator $X$ satisfies $\tr[FX]\geq0$, separability of the inconclusive operator requires
\begin{align}
    \tr[F M_0^{(S)}] = 2 - \sum_{g\in \mc{G}} a_g\notag \geq 0,\notag
\end{align}
or $\sum_g a_g \leq 2$. Since $\tr[\rho \Pi_g^{(S)}] = 1/3$ for all $g$, the inconclusive probability is bounded by
\begin{align}
    \label{eq:double tetrahedron SEP P}
   Q = 1- \sum_g a_g \tr[\rho \Pi_g^{(S)}] = 1- \frac{1}{3}\sum_g a_g
    \geq \frac{1}{3},\notag
\end{align}

This bound is in fact attainable by one-way LOCC. Let Alice perform the PGM for one copy of the ensemble states, $A_g = (2/|\mc{G}|) \op{\psi_g}{\psi_g}$. Conditioned on Alice's outcome $g$, Bob then performs a projective measurement $\{B_g, \id - B_g\}$, where $B_g = \op{\psi_g}{\psi_g}$. The effective conclusive operators are thus $M_g^{(\mathrm{LOCC}_1)} = (2/|\mc{G}|)\op{\Psi_g}{\Psi_g}$, achieving $Q^{(\mathrm{LOCC}_1)} = 1/3$ and saturating the separable bound, and we conclude that 
$ Q^{(S)}= Q^{(\mathrm{LOCC}_1)}  = 1/3$.
\end{proof}

The double tetrahedron ensemble, whose four single-qubit states form a tetrahedron on the Bloch sphere, provides an illustrative example, since the two-copy average state satisfies $\rho = P_{\mathrm{sym}}/3$. Accordingly, the global maximum confidence is given by $C_g = 3/4$, and by Proposition \ref{prop: irrep}, the inconclusive probabilities are given by
$Q^{(G)} = 0$,  and $Q^{(S)}=Q^{(\mathrm{LOCC}_1)}=1/3$.

The emergence of NLWE in this example is particularly interesting as the globally optimal conclusive measurement directions are already separable. Unlike the double BB84 ensemble, no antisymmetric component is required to achieve separability. Nevertheless, the requirement that the inconclusive operator is also separable imposes a strict restriction on the conclusive weights, resulting in a clear separation between global and separable measurements. The separability of the individual conclusive operators therefore does not guarantee that the globally optimal MCM can be implemented by separable measurements. We now turn to ensembles beyond those maximally mixed on the symmetric subspace. 



\subsection{General bounds for separable measurements}\label{sub: general sep}

In Section ~\ref{sub: irrep}, we considered ensembles for which the globally optimal measurement directions are themselves product vectors. For more general two-copy GU ensembles, however, the globally optimal measurement directions may instead be entangled. As shown in Proposition \ref{prop:cg=cs=clocc}, separable conclusive operators can nevertheless be constructed by incorporating an antisymmetric component without reducing the attainable confidence. We now investigate how the magnitude of this antisymmetric component restricts the conclusive weights and, consequently, the minimum inconclusive probability.

Recall from Proposition \ref{prop:cg=cs=clocc} that the product vector condition is satisfied when $\gamma_g^2 = -2 \mathrm{det}(\Phi_g)$, where $\Phi_g$ is the coefficient matrix of the globally optimal measurement direction $\ket{\phi_g}$. Since $\ket{\phi_g}$ are covariant under the group action, their coefficient matrices must satisfy
    $\Phi_g = U_g \Phi_1 U_g^T$.
As a result, $\mathrm{det}(\Phi_g) = \mathrm{det}(U_g)^2\mathrm{det}(\Phi_1)$, and unitarity implies
\begin{align*}
    |\gamma_g|^2 = |\gamma_1|^2 = 2|\mathrm{det}(\Phi_1)|,
\end{align*}
which is independent of $g$. The quantity $|\gamma_1|^2$ coincides with the concurrence of the globally optimal measurement direction. The magnitude of the antisymmetric component required to construct the corresponding separable measurement is therefore directly determined by the entanglement of the globally optimal measurement directions.

\begin{thm}
\label{thm: Qs}
    Let $\mc{S}$ be an equiprobable two-copy pure-state GU qubit ensemble with support spanning the symmetric subspace.  The minimum inconclusive probability required to attain the global maximum confidence $C_g = 3/|\mc{G}|$ by separable measurements is bounded by 
    \begin{align*}
        Q^{(S)} \geq 1 - \frac{3}{\tr[\rho^{-1}]\max\{|\gamma_1|^2, \frac{1 - |\gamma_1|^2}{2}\}},
    \end{align*}
    where $|\gamma_1|^2$ is the concurrence of the globally optimal measurement direction $\ket{\phi_1}$.
\end{thm}
\noindent The proof is provided in Appendix \ref{appendix: thm 4.3}. Theorem \ref{thm: Qs} establishes two constraints dependent upon the value of $|\gamma_1|^2 = 2 |\mathrm{det}(\Phi_1)|$, one arising from the positivity of the inconclusive operator, and the other arising from its separability. For $|\gamma_1|^2 \leq \frac{1}{3}$, the dominant constraint comes from separability, while for $|\gamma_1|^2 \geq \frac{1}{3}$, the dominant constraint is a result of positivity. As the concurrence $|\gamma_1|^2$ of the globally optimal measurement direction increases, a larger antisymmetric component is required to construct the corresponding product vectors of the separable measurement. Consequently, positivity of the inconclusive operator imposes increasingly restrictive constraints on the conclusive weights.

When $\gamma_1 = 0$, $\ket{\phi_1}$ must be a product vector itself, and the product rays collapse to $\ket{w_g^\pm} = \ket{\phi_g}$, and we obtain 
$Q^{(S)} \geq 1 - 6/\tr[\rho^{-1}]$.
When $\rho = P_{\mathrm{sym}}/3$, we have $Q^{(S)} =1/3$, recovering the result of Proposition \ref{prop: irrep}.

\begin{cor}
\label{cor: QG < QS}
    For an equiprobable two-copy pure-state GU qubit ensemble with support spanning the symmetric subspace, a strict separation $Q^{(G)} < Q^{(S)}$ arises if
    \begin{align*}
        \lambda_{\min}(\rho) > \frac{1}{\mathrm{tr}[\rho^{-1}]\max\{|\gamma_1|^2, \frac{1 - |\gamma_1|^2}{2}\}}.
    \end{align*}
\end{cor}

This follows directly by comparing the separable bound in Theorem \ref{thm: Qs} with the globally optimal inconclusive probability obtained in Proposition \ref{prop: MCM Q}.
Corollary \ref{cor: QG < QS} provides a sufficient condition for the emergence of NLWE in MCD in terms of the spectrum of the average state and the concurrence of the globally optimal measurement directions. 

\subsection{General bounds for one-way LOCC measurements}\label{sub: general LOCC}

Having established bounds on the minimum inconclusive probability required by separable measurements, we now turn to additional restrictions imposed by LOCC. Unlike separable measurements, one-way LOCC requires a sequential implementation of the measurement operators by two parties. As previously illustrated by the double BB84 ensemble, completeness of Alice's measurement further restricts the conclusive weights.

\begin{thm}
\label{thm: LOCC Q}
    Let $\mc{S}$ be an equiprobable two-copy pure-state GU qubit ensemble with support spanning the symmetric subspace. If the span of $\{\ket{\phi_g},\ket{\phi_h}\}$ contains two distinct product rays for every $g\neq h$, then the minimum inconclusive probability required to attain the globally optimal confidence $C_g = 3/|\mc{G}|$ by one-way LOCC measurements is bounded by
    \begin{align*}
        Q^{(\mathrm{LOCC}_1)} \geq 1 - \frac{6}{(1 + |\gamma_1|^2) \tr[\rho^{-1}]}.
    \end{align*}
\end{thm}

The proof is provided in Appendix \ref{appendix: thm 4.5}. While the separable bound arises from positivity and separability of the inconclusive operator, the one-way LOCC bound arises from completeness of Alice's measurement. When $\mathrm{span}\{\ket{\phi_g},\ket{\phi_h}\}$ contains only one distinct product ray, the local measurement directions corresponding to distinct conclusive guesses coincide. Thus a single outcome of Alice's measurement could allow Bob to identify multiple states with maximum confidence. Bob's measurement would no longer be restricted to a two-outcome POVM, and the total conclusive weight may exceed the bound $\sum_g a_g \leq 2$. With this freedom, a single outcome of Alice's measurement could support multiple conclusive guesses by Bob, each with global maximum confidence.

This situation arises for the double trine ensemble, for which the six local measurement directions reduce to only three distinct directions \cite{Chitambar2014}. Each distinct measurement direction is orthogonal to one of the ensemble states. Alice can therefore perform the three-outcome POVM with elements $A_g = \frac{2}{3}\op{\psi_g^\perp}{\psi_g^\perp}$, leaving Bob to discriminate between the two remaining candidate states. If Bob implements the same POVM, two candidates are eliminated when Alice and Bob's outcomes differ, and they distinguish the remaining state with confidence $C_g = 1$. Otherwise, when their outcomes coincide, they obtain an inconclusive result, with probability $Q^{(\mathrm{LOCC}_1)} = \frac{1}{2}$. This illustrates the necessity of the distinctness assumption in Theorem \ref{thm: LOCC Q}.

\begin{cor}
    \label{cor: Qs < Qlocc1}
    Consider an equiprobable two-copy pure-state GU qubit ensemble satisfying the conditions of Theorem \ref{thm: LOCC Q}. If the separable bound in Theorem \ref{thm: Qs} is tight, a strict separation between the optimal separable and one-way LOCC inconclusive probabilities occurs when
    $
        0 < |\gamma_1|^2 < 1$.
\end{cor}

\noindent This follows by comparing the bounds in Theorems \ref{thm: Qs} and \ref{thm: LOCC Q}, since
\begin{align}
    \max\Big\{ |\gamma_1|^2 , \frac{1 - |\gamma_1|^2}{2}\Big\} < \frac{1+ |\gamma_1|^2}{2},
\end{align}
whenever the concurrence lies strictly between $0$ and $1$.

\subsection{Cyclic equatorial ensembles}\label{sub: cyclic}

We now apply the general results of Sections \ref{sub: general sep} and \ref{sub: general LOCC} a family of two-copy GU ensembles. In particular, we consider cyclic ensembles distributed along the equator of the Bloch sphere. Consider an equiprobable ensemble of two copies of the cyclically symmetric qubit states $\ket{\Psi_g}=\ket{\psi_g}\otimes \ket{\psi_g}$, where
\begin{align}
\label{eq:cyclic}
    \ket{\psi_g} &= \frac{1}{\sqrt{2}}\big(\ket{0} + e^{i \theta_g}\ket{1}\big),
\end{align}
with $\theta_g=2 \pi (g-1) /|\mc{G}|$ and $|\mc{G}| \geq 3$. The ensemble is generated by applications of the unitary $U = \op{0}{0} + e^{2 \pi i / |\mc{G}|} \op{1}{1}$. All such ensembles produce identical average state
\begin{align}
    \rho = \frac{1}{4}\op{00}{00} + \frac{1}{2}\op{\Psi^+}{\Psi^+} + \frac{1}{4}\op{11}{11}.
\end{align} 
which is independent of $|\mc{G}|$. 

\begin{prop}
    \label{prop: cyclic}
    For an equiprobable two-copy cyclic equatorial ensemble with $|\mc{G}| \geq 3$, the globally optimal confidence $C_g = 3 / |\mc{G}|$ is attainable with minimum inconclusive probabilities $Q^{(G)} = 1/4$ and $Q^{(S)} = 1/2$. Furthermore, if the distinctness condition of Theorem \ref{thm: LOCC Q} is satisfied, then $Q^{(\mathrm{LOCC}_1)} \geq 5/8$.
\end{prop}

\begin{proof}
By the results of Section \ref{sec:GU MCM}, the global maximum confidence and inconclusive probability are given by $C_g = 3/|\mc{G}|$ and $ Q^{(G)} = 1/4.$ Since these ensembles share the same average state $\rho$ and the seed state, they also share $\tr[\rho^{-1}] = 10$ and $ |\gamma_1|^2 = 3/5.$
Substituting these quantities into Theorem \ref{thm: Qs} yields
    $Q^{(S)} \geq 1/2$.

To establish the tightness of the separable bound, choose conclusive weights $a_g = 8/(3|\mc{G}|)$ for all $g$. Using the conclusive measurement operators defined in Eq. \eqref{eq: Mtilde S}, and the fact that  $\sum_{g \in \mc{G}} \op{\phi_g}{\phi_g} = (|\mc{G}|\rho^{-1})/\tr[\rho^{-1}]$, we find
\begin{align*}
    M_0^{(S)}
    &= \frac{1}{3}\op{00}{00} + \frac{2}{3}\op{\Psi^+}{\Psi^+} + \frac{1}{3}\op{11}{11}=\frac{4}{3}\rho
\end{align*}
which is indeed positive semidefinite and separable. 
Finally, when the distinctness condition of Theorem \ref{thm: LOCC Q} is satisfied, substitution directly yields 
$
    Q^{(\mathrm{LOCC}_1)} \geq 5/8$.
\end{proof}
\section{Conclusion}
In this work, we have analyzed how locality restrictions affect maximum-confidence discrimination of geometrically uniform ensembles. By exploiting group covariance, we have characterized globally optimal MCMs for equiprobable pure-state GU ensembles. We further showed that the pretty-good measurement simultaneously realizes optimal MED and MCD when the group representation is irreducible on the ensemble support.

For ensembles of two identical copies of pure qubit states, we have established that globally optimal confidence is always simultaneously attainable for all states by one-way LOCC. However, separations between measurement classes can arise in the minimum inconclusive probability required to attain this confidence. In particular, the double BB84 ensemble exhibits NLWE in MCD despite its absence in MED. Furthermore, we have shown a strict advantage in two-way over one-way classical communication in LOCC.

Our general results identify the emergence of these separations. While the concurrence of the globally optimal conclusive measurement directions determines the structure of the corresponding separable operators, completeness of local measurements provides an additional restriction under one-way LOCC. We find that NLWE can arise even when the globally optimal conclusive measurement operator directions are product vectors themselves.

Future work could extend these results to higher-dimensional systems and ensembles consisting of more than two copies. The operational implications of these measurement hierarchies may be explored in the context of quantum cryptographic protocols, in which both the reliability and rate of conclusive outcomes are operationally significant.

\section*{Acknowledgments}
A.H. and E.C. acknowledge support from NSF Grant No. 119348. H.L. acknowledges financial support from the Business Finland project BEQAH and a mobility grant from the University of Jyväskylä. 

\newpage

\bibliography{paper_refs.bib}

\appendix

\section{Proofs for the double BB84 ensemble}

\subsection{Proof of Proposition \ref{prop: bb84 SEP}}
\label{appendix: prop 3.2}

Adding the antisymmetric projector to $\Pi_g$ can construct a separable measurement that attains the global maximum confidence. In fact, a set of operators satisfying 
\bea
\tr[(3 \rho - \rho_g) M_g]=0
\eea
constitutes an MCM \cite{Lee2022}. Since $3 \rho - \rho_g \succeq 0$, an MCM element lies in the two-dimensional subspace $\mathrm{supp} (M_g) \subseteq \mathrm{span} \{ \ket{\phi_g}, \ket{\Psi^-}\} $. Each of these subspaces contains exactly two distinct product vectors,
defined by Eq.'s \eqref{eq: wg_pm} and \eqref{eq: vg_pm} in Section \ref{sub:nlwe bb84},
and we take $\ket{\psi_g^\perp}=U^{g-1} \ket{1}$. 
Note that $\langle v^{\pm}_1 | v^{\pm}_3\rangle=\langle v_2^{\pm} | v_4^{\pm}\rangle=0$, so the eight states $\{ \ket{v_g^{\pm}}\}$ form four orthonormal bases. 

Since $\ket{w_g^\pm}$ are the only product states in the kernel of $3 \rho - \rho_g$, any separable conclusive operator attaining
the maximum confidence $C_g=3/4$ for all $g$ must be of the form
\bea
M_g^{(S)}=a_g\ketbra{w_g^+}+b_g\ketbra{w_g^-},
\eea
where $a_g,b_g\geq 0$.
Since $\{\ket{\Psi_g}\}$ are invariant under the SWAP operation and covariant under the group action $U_g$, we can without loss of generality consider a separable MCM of the form
\bea
M_g^{(S)}=a (\ketbra{w_g^+} +  \ketbra{w_g^-})=a (\Pi_g^+ \otimes \Pi_g^-+\Pi_g^- \otimes \Pi_g^+)
\eea
where $\Pi_g^{\pm}=\ketbra{v_g^\pm}$. The remaining task is to find the optimal $a$ that minimizes the inconclusive probability such that the inconclusive operator is separable. 
Let $\Omega^{(S)}=\sum_g \ketbra{w_g^+}+\ketbra{w_g^-}$ so that $
a\leq \frac{1}{\lambda_{\max} (\Omega^{(S)})}=\frac{1}{3}$ must be satisfied to ensure that the inconclusive operator $M_0=\mathbb{I}-a\Omega^{(S)}$ is positive.
However, when the upper bound $a=\frac{1}{3}$ is saturated, $M_0=\frac{2}{3}\ketbra{\Phi^+}
+\frac{1}{3}\ketbra{\Phi^-}
+\frac{1}{3}\ketbra{\Psi^+}$,
which is separable since its partial transpose has nonnegative eigenvalues. Therefore, the entire measurement is separable at $a=\frac{1}{3}$, and so $Q^{(S)}=\frac{1}{2}$.

\subsection{Proof of Proposition \ref{prop: bb84 LOCC1}}
\label{appendix: prop 3.3}
In a one-way LOCC protocol, Alice first performs a local measurement
and communicates her outcome to Bob. Bob then performs a conditional local measurement and makes a final decision based on both measurement
outcomes. To attain the global maximum confidence, the measurement must take the form 
\bea
M_g^{(LOCC_1)}=r_g^{+} \Pi_g^{+}\otimes \Pi_g^{-}+r_g^{-} \Pi_g^{-}\otimes \Pi_g^{+},
\eea
where $r_g^{\pm} \geq 0$. Since the eight local projectors $\{\Pi_g^\pm\}$ are distinct,
each conclusive outcome of Alice's measurement uniquely determines
the corresponding conclusive measurement direction for Bob.
Without loss of generality, Alice's conclusive measurement operators
can thus be taken as $A_g^\pm = r_g^\pm\Pi_g^\pm$, satisfying
\bea
\sum_g(r_g^+\Pi_g^++r_g^-\Pi_g^-)\preceq\id.
\eea
Conditioned on Alice's outcome $(g,\pm)$, Bob performs the
projective measurement $\{\Pi_g^\mp,\id-\Pi_g^\mp\}$, with
the first outcome identifying state $g$ and the second yielding
an inconclusive result. Taking the trace of Alice's measurement constraint gives an upper bound
$\sum_g(r_g^++r_g^-)\leq 2.$
Since $\tr[\rho(\Pi_g^\pm\otimes\Pi_g^\mp)]=3/16$
for all $g$, the inconclusive probability is bounded by
\begin{align}
Q^{(\mathrm{LOCC}_1)}
=1 - \tr\left[\rho\sum_g M_g^{(\mathrm{LOCC}_1)}\right]
=1 - \frac{3}{16}\sum_g(r_g^++r_g^-)
\geq \frac{5}{8}.
\end{align}
This bound is attainable by choosing $r_g^+=r_g^-=1/4$
for all $g$. Indeed, since the eight local projectors form
four orthonormal bases, we have
$\frac{1}{4}\sum_g(\Pi_g^++\Pi_g^-)=\id$. 
The minimum inconclusive probability attainable by one-way
LOCC is therefore
\bea
Q^{(\mathrm{LOCC}_1)}=\frac{5}{8}.
\eea
We have thus shown a lower bound on $Q^{\mathrm{(LOCC_1)}}$ and constructed a one-way LOCC protocol that attains it.


\section{Proofs of general results for two-copy GU ensembles}

\subsection{Proof of Theorem \ref{thm: Qs}}
\label{appendix: thm 4.3}

Recall from Proposition \ref{prop:cg=cs=clocc} that the product vectors attaining the global maximum confidence are given by
\begin{align}
    \ket{w_g^\pm} = \frac{1}{\sqrt{1 + |\gamma_1|^2}}(\ket{\phi_g} \pm \gamma_g \ket{\Psi^-}).
\end{align}
Since $\gamma_g^2 = -2\mathrm{det}(\Phi_g)$, the quantity $|\gamma_g|^2$ corresponds to the concurrence of the globally optimal measurement direction $\ket{\phi_g}$. By group covariance, this is identical for all $g$, and hence $|\gamma_g|^2 = |\gamma_1|^2$. These product vectors are the only product rays in the kernel of $3\rho - \rho_g$, and therefore any separable operator attaining the global maximum confidence must be a nonnegative linear combination of the projectors $\op{w_g^\pm}{w_g^\pm}$.

Since the ensemble consists of two identical copies of each state, exchanging the two subsystems does not alter the measurement statistics. Averaging a separable POVM with its SWAP-transformed measurement,
\begin{align}
    \label{eq: symmetric MgS}
    \Pi_g^{(S)} &\mapsto \frac{1}{2}( \Pi_g^{(S)} + \mathbb{F}\Pi_g^{(S)}\mathbb{F}),\\
    \label{eq: symmetric M0}
    M_0^{(S)} &\mapsto \frac{1}{2}( M_0^{(S)} + \mathbb{F}M_0^{(S)} \mathbb{F}),
\end{align}
therefore preserves separability, confidence, and inconclusive probability. Using $\mathbb{F}\ket{w_g^\pm} = \ket{w_g^\mp}$, the symmetrized conclusive operators can be written 
\begin{align}
    \Pi_g^{(S)} &= \frac{1}{2}\big( \op{w_g^+}{w_g^+} + \op{w_g^-}{w_g^-}\big)\\
    \label{eq: Mtilde S}
    &= \frac{1}{1 + |\gamma_1|^2}( \op{\phi_g}{\phi_g} + |\gamma_1|^2 P_{\mathrm{anti}}),
\end{align}
and we may restrict the optimization to equally weighted product projectors without loss of generality.


Although the antisymmetric component is necessary to construct separable measurement directions, it does not contribute to the conclusive probability as the ensemble is supported entirely on the symmetric subspace. Consequently,
\begin{align}
\label{eq:Pcon_gen}
Q^{(S)} &= 1- \sum_{g\in \mc{G}} a_g \tr[\rho \Pi_g^{(S)}] = 1- \frac{3}{(1 + |\gamma_1|^2 )\tr[\rho^{-1}]}\sum_{g\in \mc{G}} a_g, 
\end{align}
where we have used $\bracket{\Psi_g}{\rho^{-1}}{\Psi_g} = 3$, and, by group covariance, $\bracket{\Psi_1}{\rho^{-2}}{\Psi_1} = \tr[\rho^{-1}]$.
Minimizing the inconclusive probability therefore reduces to maximizing the sum of conclusive weights, subject to the separability and positivity of the inconclusive operator.

Since the inconclusive operator must be positive semi-definite, projecting onto the antisymmetric subspace and using $\Pi_g^{(S)}$ in Eq. \eqref{eq: Mtilde S} gives
\begin{align*}
\tr[P_{\mathrm{anti}}M_0^{(S)}]=1 - \frac{|\gamma_1|^2}{1 + |\gamma_1|^2}\sum_{g\in \mc{G}} a_g
    \geq 0.
\end{align*}
The inconclusive probability is then bounded by $Q^{(S)} \geq 1- 3/(|\gamma_1|^2 \tr[\rho^{-1}])$.
Additionally, since the inconclusive operator must be separable, it must satisfy $\tr[FM_0^{(S)}] \geq 0$. As
$\tr[F\Pi_g^{(S)}] = (1-|\gamma_1|^2)/(1 + |\gamma_1|^2)$,
we have
\begin{align*}
    \tr[FM_0^{(S)}]
    = 2 - \frac{1-|\gamma_1|^2}{1 + |\gamma_1|^2}\sum_{g\in \mc{G}} a_g
    \geq 0.
\end{align*}
The inconclusive probability is therefore bounded by 
\begin{align}
\label{eq: Qs general}
    Q^{(S)} \geq 1 - \frac{3}{\tr[\rho^{-1}]\max\{|\gamma_1|^2, \frac{1 - |\gamma_1|^2}{2}\}}.
\end{align}

\subsection{Proof of Theorem \ref{thm: LOCC Q}}
\label{appendix: thm 4.5}
    We first show that the local projectors associated with distinct guesses do not coincide if and only if $\mathrm{span}\{\ket{\phi_g},\ket{\phi_h}\}$ contains two distinct product rays for every $g\neq h$. Adding the product vectors $\ket{w_g^+}$ and $\ket{w_g^-}$ in Eq. \eqref{eq: wg product}, we obtain $\ket{\phi_g} \propto \ket{v_g^+} \otimes \ket{v_g^-} + \ket{v_g^-} \otimes \ket{v_g^+}$. Suppose $\Pi_g^X = \Pi_h^Y$ for some $g\neq h$ and $X,Y \in \{+,-\}$. Since $\Pi_g^\pm = \op{v_g^\pm}{v_g^\pm}$, the corresponding local vectors coincide with a common local direction $\ket{v}$ up to a phase. Then we may write
\begin{align*}
    \ket{\phi_g} &= \ket{v} \otimes \ket{u_g} + \ket{u_g} \otimes \ket{v}\\
    \ket{\phi_h} &= \ket{v} \otimes \ket{u_h} + \ket{u_h}\otimes \ket{v}.
\end{align*}
An arbitrary vector in their span is given by
\begin{align}
\label{eq: lemma arbitrary w}
    \ket{w} = \alpha \ket{\phi_g} + \beta \ket{\phi_h} = \ket{v} \otimes \ket{u} + \ket{u} \otimes \ket{v},
\end{align}
where $\ket{u} = \alpha \ket{u_g} + \beta\ket{u_h}$. Writing $\ket{u}$ in the basis $\{\ket{v}, \ket{v^\perp}\}$, we have $\ket{u} = a\ket{v} + b\ket{v^\perp}$. Then 
\begin{align}
\label{eq: lemma w}
    \ket{w} = 2a\ket{vv} + b (\ket{v v^\perp} + \ket{v^\perp v}),
\end{align}
whose coefficient matrix has vanishing determinant if and only if $b=0$, i.e. $\ket{u} \propto \ket{v}$. Therefore the span contains only one distinct product ray, $\ket{v} \otimes \ket{v}$.

To show the converse, suppose that $\mathrm{span}\{\ket{\phi_g},\ket{\phi_h}\}$ contains one distinct product ray, denoted by $\ket{v} \otimes \ket{v}$. Let $W$ denote the coefficient matrix of an arbitrary vector $\ket{w}$ in this span, expressed in the local basis $\{\ket{v}, \ket{v^\perp}\}$. The linear combination $\ket{w} + c \ket{v} \otimes \ket{v}$ also belongs to the span, and has coefficient matrix
\begin{align*}
    \begin{pmatrix}
        W_{11} + c & W_{12}\\
        W_{12} & W_{22}
    \end{pmatrix},
\end{align*}
with determinant $\mathrm{det}(W) + cW_{22}$. If $W_{22}\neq 0$, there exists a choice of $c$ such that this determinant is zero, which implies there is a second distinct product ray in the span, contradicting the assumption. Therefore, $W_{22}=0$ for every vector in the span, and $\ket{w}$ can again be expressed as in Eq. \eqref{eq: lemma w}. 

Working backwards, we recover Eq. \eqref{eq: lemma arbitrary w} where $\ket{v}$ is fixed by the unique product ray $\ket{v}\otimes \ket{v}$ and $\ket{u} = W_{11}/2 \ket{v} + W_{12} \ket{v^\perp}$ depends on the particular vector $\ket{w}$. Choosing $\ket{w} = \ket{\phi_g}$ and $\ket{w} = \ket{\phi_h}$, respectively, yields
\begin{align*}
    \ket{\phi_g} &= \ket{v} \otimes \ket{u_g} + \ket{u_g} \otimes \ket{v}\\
    \ket{\phi_h} &= \ket{v} \otimes \ket{u_h} + \ket{u_h} \otimes \ket{v}.
\end{align*}
Both decompositions share the fixed local direction $\ket{v}$, and thus $\Pi_g^X = \Pi_h^Y$ for some $X,Y \in \{+,-\}$.

    We now proceed with the proof of Theorem \ref{thm: LOCC Q}. Recall from Proposition \ref{prop:cg=cs=clocc} that the product vectors attaining the globally optimal confidence can be expressed as $\ket{w_g^{\pm}} = \ket{v_g^\mp} \otimes \ket{v_g^\pm}$, with corresponding local projectors $\Pi_g^\pm = \op{v_g^\pm}{v_g^\pm}$. Thus the conclusive operators of a one-way LOCC MCM must take the form
    \begin{align}
        \label{eq: MgLOCC1}M_g^{(\mathrm{LOCC}_1)} = x_g \Pi_g^+ \otimes \Pi_g^- + y_g \Pi_g^- \otimes \Pi_g^+, 
    \end{align}
    where $x_g, y_g \geq 0$ and $a_g = x_g + y_g$.

    Since every conclusive operator must have support on one of the conclusive measurement directions, Alice's conclusive measurement operators must be proportional to the local projectors $\Pi_g^\pm$. We write Alice's operators as $A_g^\pm = r_{g,\pm} \Pi_g^\pm$ where $r_{g,\pm}\geq 0$. Completeness of Alice's measurement requires
    \begin{align*}
        \sum_{g, \pm}r_{g,\pm}\Pi_g^\pm \preceq \id.
    \end{align*}
    Taking the trace yields
        $\sum_{g,\pm}  r_{g,\pm} \leq 2$.

    Because the local projectors associated with distinct guesses do not coincide, each conclusive outcome of Alice's measurement $(g,\pm)$, then uniquely determine Bob's successive measurement, which must  necessarily be proportional to $\Pi_g^\mp$. Bob's measurement can therefore be expressed as the two-outcome POVM
    \begin{align*}
        \{B_{g\mp} , B_0\} = \{s_{g,\mp} \Pi_g^\mp , \id - s_{g,\mp} \Pi_g^\mp\},
    \end{align*}
    where $0 \leq s_{g,\mp} \leq 1$. It follows that $x_g = r_{g,+} s_{g,-}$ and $y_g = r_{g,-}s_{g,+}$, and necessarily $x_g \leq r_{g,+}$ and $y_g \leq r_{g,-}$. Therefore the weights are bounded
    \begin{align*}
        \sum_{g\in \mc{G}} a_g = \sum_{g \in \mc{G}} x_g + y_g \leq \sum_{g,\pm} r_{g,\pm} \leq 2.
    \end{align*}

    As established in the proof of Theorem \ref{thm: Qs}, $\tr[\rho \op{w_g^\pm}{w_g^\pm}]= \frac{3}{(1 + |\gamma_1|^2) \tr[\rho^{-1}]}$, and therefore 
    the inconclusive probability is bounded by
    \begin{align}
        Q^{(\mathrm{LOCC}_1)} = 1 - \frac{3}{(1 + |\gamma_1|^2) \tr[\rho^{-1}]}\sum_g a_g \geq 1 - \frac{6}{(1 + |\gamma_1|^2) \tr[\rho^{-1}]}.
    \end{align}

\end{document}